\RequirePackage{fix-cm}
\documentclass{asi2lab}
\usepackage{asi2geist}

\title{The Exact Threshold for EFX with Monotone Valuations}
\author{Guanyu Cui\affil{1,2}, Zihe Wang\affil{1,2}, Zhewei Wei\affil{1,2}}
\affiliation{1}{Gaoling School of Artificial Intelligence, Renmin University of China}
\affiliation{2}{ASI\textsuperscript{2} Lab}
\metadata{Lean 4 proof of Theorem~\ref*{thm:main}}{\href{https://github.com/ASI2Lab/MonoEFX}{\texttt{github.com/ASI2Lab/MonoEFX}}}
\hypersetup{pdfauthor={Guanyu Cui, Zihe Wang, Zhewei Wei}}

\begin{document}

\begin{abstract}
An allocation is \highlight{envy-free up to any good (EFX)} if, for every pair of agents $i,j$ and every good $g$ in $j$'s bundle, $i$ values her own bundle at least as much as $j$'s bundle without $g$. This must hold even when removing $g$ leaves $i$'s value for $j$'s bundle unchanged.

We prove that a complete EFX allocation always exists for $n$ agents with arbitrary monotone valuations over \highlight{at most $n+4$ indivisible goods}. Together with the weighted-coverage counterexamples of Akrami, Mackenzie, Mayorov, Mehlhorn, Srinivas, Suzuki, and Weidenbach, this gives \highlight{the exact threshold} for every $n\ge 3$ under both monotone and monotone submodular valuations.

Our polynomial-time algorithm uses \highlight{$O(n^2)$ deterministic value queries}. This bound is optimal up to constant factors for $n+1$ to $n+4$ goods, even for weighted coverage. All queries involving two or more goods use subsets of a single set of at most seven goods.

In the key case, three agents hold two goods each, a seventh good is unassigned, and all other agents hold singletons. We seek a complete EFX allocation without reducing any singleton holder's value. An auxiliary matching allows pairs to overlap, so we can exchange one pair at a time. If no such allocation existed, these exchanges would force the three agents to share a favorite among the seven goods. We derive a contradiction by studying which pairs of the other six goods can be assigned together.
\end{abstract}

\maketitle

\section{Introduction}\label{sec:intro}

Mahara \cite{Mah24} proved EFX for $m\le n+3$ goods under monotone valuations. With three agents, seven goods always admit EFX but eight can fail \cite[Theorems~1.1--1.2]{AMM26}. Weighted coverage gives counterexamples for $n\ge 3$ and $m\ge n+5$ \cite[Theorem~1.3]{AMM26}. Bratby \cite{Bra26} proved existence for $m=n+4$ under additive valuations. For arbitrary monotone valuations, we settle the case left open in \cite[p.~25]{AMM26}, namely $n\ge 4$ and $m=n+4$.

Let $N=\{1,\dots,n\}$ be the agents and $M$ the $m$ goods. Each agent $i$ has a valuation $v_i\colon 2^M\to\mathbb{R}_{\ge 0}$ satisfying $v_i(S)\le v_i(T)$ whenever $S\subseteq T$. We write $v_i(g)$ for $v_i(\{g\})$. A complete allocation is a partition $M=X_1\sqcup\dots\sqcup X_n$, where bundles may be empty. It is \emph{envy-free up to any good} if
\begin{equation}\label{eq:efx}
v_i(X_i)\;\ge\;v_i(X_j\setminus\{g\})\qquad\text{for all } i,j\in N\text{ and all } g\in X_j.
\end{equation}
As in \cite{PR20,AMM26}, EFX (also EFX$_0$) tests every deletion, even if $v_i(X_j\setminus\{g\})=v_i(X_j)$. The original definition for additive valuations \cite[Definition~4.5]{CKM19} tests only goods with $v_i(g)>0$.

\begin{theorem}\label{thm:main}
For every $n\ge 1$ and $m\le n+4$, every instance with monotone valuations admits a complete EFX allocation.
\end{theorem}
Our proof of Theorem~\ref{thm:main} is purely combinatorial and requires no computational certificate. We formalized Theorem~\ref{thm:main} and Lemma~\ref{lem:seven} in Lean~4.
\newpage
Weighted coverage sums the nonnegative weights of the features a bundle covers. It is monotone and submodular, so Theorem~\ref{thm:main} and \cite[Theorem~1.3]{AMM26} yield the following.

\begin{corollary}\label{cor:threshold}
Fix $n\ge 3$ and a valuation class among monotone, monotone submodular, and weighted-coverage valuations. The numbers of goods $m$ for which all $n$-agent instances in this class admit a complete EFX allocation are exactly $0\le m\le n+4$.
\end{corollary}

Two agents always admit EFX \cite{PR20}. The negative result does not cover additive valuations.

\paragraph{Why seven goods?}
Pad to $m=n+4$ with dummies ignored by all valuations. Break ties in favor of larger bundles, then by a distinct index. Adding a good now strictly improves a bundle. Strict preferences persist, so we can undo the tie-breaking and discard the dummies at the end.

Let each agent in turn take her favorite remaining good. The four leftover goods form a set $S$. Each agent could have taken any good in $S$ on her turn, so she values her singleton at least as much as every good in $S$. This is the guarantee we maintain as $S$ grows.

Call a partial allocation \emph{admissible} for $S$ if it is EFX, all bundles are nonempty, each good outside $S$ forms a singleton bundle, and each agent gets at least the value of her favorite good in $S$. Call an unassigned good a \emph{spare}. The initial allocation is admissible. For each fixed $S$ with $4\le|S|\le 7$, Section~\ref{sec:search} proves the following.
\begin{quote}\itshape
If an admissible allocation exists, we can find one that is complete or one that has a spare, an unenvied outside singleton and no singleton in $S$.
\end{quote}

\paragraph{One step.}
In the second case, give a spare $g\in S$ to the holder of an unenvied outside singleton $\{h\}$. To check EFX for the new pair, consider the two possible deletions.
\begin{itemize}
\item Deleting $h$ leaves $g$. By the guarantee for $S$, each agent values her bundle at least as much as $g$.
\item Deleting $g$ leaves $h$. Each agent values her bundle at least as much as $h$ because $\{h\}$ was unenvied.
\end{itemize}
The recipient gains and everyone else keeps her bundle, so all other deletion tests still hold. If goods remain unassigned, bring $h$ into $S$. Everyone already meets the guarantee for $h$ and all remaining outside goods are singletons, so the allocation is admissible for the enlarged set.

\paragraph{At most four searches.}
We start with four goods in $S$ and add one before each subsequent search. To see why we can stop at seven, consider an incomplete allocation returned by the search, just before we add a spare. Of the $n$ bundles, $n+4-|S|$ are outside singletons. Each of the remaining $|S|-4$ bundles lies inside $S$ and contains at least two goods. Thus the number of spares is at most
\[
|S|-2(|S|-4)=8-|S|.
\]
\begin{center}
\begin{tabular}{@{}l@{\qquad}cccc@{}}
\sflabel{Goods in $S$} & 4 & 5 & 6 & 7\\
\sflabel{Bundles inside $S$} & 0 & 1 & 2 & 3\\
\sflabel{Upper bound on spares before the addition} & 4 & 3 & 2 & 1
\end{tabular}
\end{center}
If the search at seven goods leaves anything unassigned, the three inside bundles must be pairs and exactly one spare remains. Adding it to the unenvied outside singleton completes the allocation. Starting from four goods, $S$ can therefore grow at most three times. We need at most four searches, one for each possible size of $S$.

\paragraph{What makes the last step different?}
Adding the spare to a pair would leave a pair after each deletion. Our guarantee for single goods no longer suffices. With at most two inside bundles, paths of envy lead us to an unenvied outside singleton. With three, we use an auxiliary matching to decide which pairs we can assign together while protecting the outside agents. Section~\ref{sec:queries} gives an algorithm and tight deterministic query bounds for $1\le m-n\le 4$.
\newpage
\section{Reducing the problem to three pairs}\label{sec:search}

We adapt the priority argument of Mahara \cite{Mah24} and Bratby \cite{Bra26} to a fixed set $S$. Even for three agents, completing EFX may force a loss \cite[Theorem~17 in the preprint]{Mah24}. At seven goods we allow only the three agents holding pairs to lose value.

\begin{lemma}[Seven goods]\label{lem:seven}
Let $O$ be a set of seven goods. Give three agents, called \emph{core agents}, disjoint pairs in $O$. Give each other agent a distinct singleton outside $O$, using all of $M\setminus O$. Suppose each agent values her bundle at least as much as every single good in $O$. Then some allocation admissible for $O$ gives each outside agent at least the value of her original singleton and satisfies one of the following conditions.
\begin{enumerate}[label=\textup{(\roman*)},leftmargin=2em,nosep]
\item The allocation is complete.
\item There are three pairs and exactly one spare in $O$, and some outside singleton is unenvied.
\end{enumerate}
\end{lemma}

In (ii), adding the spare to that singleton gives complete EFX with the same bounds (Section~\ref{sec:intro}).

Sections~\ref{sec:pairs}--\ref{sec:triangle} prove the lemma. For weak preferences, break ties as above, favoring each outside agent's own good among tied singletons. A tied pair wins by size.

\paragraph{The search for a fixed set.}
Fix $S$ and choose an admissible allocation $X$ with lexicographically largest utility vector in a fixed agent order \cite{Mah24,Bra26}. Suppose there is a spare. Adding it to any singleton in $S$ would improve $X$ and preserve admissibility, since either deletion leaves a single good in $S$. Thus every inside bundle has size at least two.

For $|S|=7$ we have three pairs and one spare, so we apply Lemma~\ref{lem:seven} with $O=S$. For $|S|\le 6$ there are at most two inside bundles. We show that some outside singleton is unenvied.

\paragraph{Paths of envy.}
Draw $i\to j$ if $i$ prefers $j$'s bundle to her own \cite{LMMS04}. Rotating a cycle would improve all its agents and preserve every deletion test, so the graph is acyclic. Every agent is reachable from a source, an agent whose bundle nobody envies. Suppose all sources are inside.

\paragraph{A source cannot reach everyone.}
Take a source $s$ and a spare $g$. Choose an inclusion-minimal set $Z\subseteq X_s\cup\{g\}$ that someone prefers to her own bundle \cite{CKMS21}. Such a set exists because $s$ wants the full set. By minimality nobody prefers any proper subset of $Z$ to her own bundle.

If $s$ reaches an agent who wants $Z$, give each agent on the path the next bundle and give the last agent $Z$. This frees $X_s$ for use in $Z$. All agents on the path improve, and the only new deletion tests are those for $Z$, which hold by minimality. Even a path of length zero contradicts optimality. Thus no agent who wants $Z$ is reachable from $s$.

\paragraph{The two-source case.}
There are therefore exactly two sources $A,B$, with $A$ earlier in the order. Choose $Z$ for $B$. It uses $g$ since $X_B$ is unenvied, and omits a good of $X_B$ since $B$ does not want $Z$.

Temporarily give $Z$ to $B$ and return the omitted goods to the pool. Now $A$ reaches everyone. Indeed, every agent who wanted $Z$ was reachable from $A$ along a path avoiding $B$. That path now extends to $B$. Since $B$'s utility fell, she keeps all her outgoing arcs, so $A$ can also reach everyone formerly reachable from $B$.

Only $B$ can now fall below her bound or fail a deletion test. Minimality protects everyone else against deletions from $Z$. For $B$, only deletions from $X_A$ can cause trouble, since everyone except $A,B$ holds a singleton. We remove $X_A$ in either of two ways.

\emph{If $B$ falls below her bound,} shift along a path from $A$ to $B$, giving $B$ her favorite singleton in $S$. Its good lies outside $Z$ by monotonicity, so it is either spare or freed from $X_A$ by the shift. The singleton meets $B$'s bound and introduces only the empty remainder.

\emph{If $B$ meets her bound,} repeat the minimal-set operation from $A$ using the temporary utilities and a spare in $S\setminus Z$ released by $B$. Since $A$ reaches everyone, a path to an agent who wants the new set exists. Its shift removes $X_A$, and minimality protects every deletion from the new set.

In either case, $B$ values her final bundle at least as much as $Z$. By monotonicity, she therefore passes every deletion test against $Z$. Both shifts restore admissibility. Agent $A$ improves, and only the later agent $B$ could have lost relative to $X$. This contradicts our choice of $X$ and proves Theorem~\ref{thm:main} subject to Lemma~\ref{lem:seven}.

\section{Comparing pairs by matching}\label{sec:pairs}

Assume neither (i) nor (ii) of Lemma~\ref{lem:seven} is possible. We will derive a contradiction. Call the lemma's lower bounds \emph{thresholds}. For a core agent this is the value of her favorite good in $O$. For an outside agent it is the value of her original singleton. Each threshold covers every single good in $O$.

Assigning three disjoint pairs and all outside singletons to agents who meet their thresholds already gives partial EFX. Every deletion leaves either the empty set or a single good in $O$. Thus we can test a choice of three disjoint pairs by matching bundles to agents.

\paragraph{Which pairs can we use together?}
Write $ab$ for the pair $\{a,b\}$, called an \emph{edge}. A list of at most three edges is \emph{feasible} if we can match its entries and all outside singletons to distinct agents, each of whom meets her threshold. Outside singletons may change hands, as in Bratby's additive case \cite{Bra26}. Unmatched agents are \emph{free}.

Our auxiliary test also allows overlaps and repetitions. For example, $ab,ac,ac$ asks whether one agent can take $ab$ and two others can each take $ac$ while we still match all outside singletons. This lets us change one entry at a time without checking disjointness at each step. Only a triple of \emph{disjoint} edges yields an allocation of the six goods it uses. Call an edge in such a feasible triple \emph{live}, and two edges in a common such triple \emph{partners}.

\paragraph{Exchanging entries.}
Rank matchings lexicographically in a fixed agent order, with free agents holding the empty set. Rank lists by their best matchings. Distinct multisets have distinct ranks because they assign different bundles to at least one agent and we have broken ties.

Superimpose two matchings, identifying common copies one for one, including all outside singletons. If an edge occurs more often on the left, start at any of its \emph{excess} copies. Follow its assignment to an agent, then that agent's assignment on the right, and so on. The path yields one of two exchanges, a special case of exchange for transversal valuated matroids \cite{FO22}.
\begin{itemize}
\item At an agent free on the right we can \emph{add} the starting copy on the right, filling just that vacancy. Each agent on the path takes her assignment from the left.
\item At an excess copy on the right we can \emph{swap} the two end copies by flipping the path in both matchings. Vacancies stay fixed. The first agent in priority order whose bundle changes exchanges her two bundles. She gains on one side, so that matching strictly improves.
\end{itemize}
The paths from excess left copies are disjoint. If the left list is longer by $k$, at least $k$ paths end at right vacancies because there are too few excess right copies.

\paragraph{A rule for optimal lists.}
Given a menu of optional edges, take a longest feasible list, breaking ties by rank. Optional edges may be used repeatedly. Outside singletons are always required.
\begin{quote}\itshape
We may add optional edges and also require exactly one copy of an edge outside the enlarged menu. If the new problem is feasible, the number of copies of each old edge in the optimal list cannot increase.
\end{quote}
If an old edge gained a copy, start at that excess copy in the new optimum and follow the path to the old optimum. An addition would contradict the old maximum length. A swap would trade two old optional edges, since the old optimum used only old options. Both lists would retain their lengths and any newly required copy would stay in place. One optimum would strictly improve.

\begin{lemma}[Replacing a losing edge]\label{lem:replace}
For partners $x,y$, let $T=O\setminus(x\cup y)$. Take the best feasible triple keeping at least one of $x,y$, at most one copy of each, with all other edges inside $T$. It keeps exactly one. If it keeps $y$, then for any feasible matching containing $x$, there is a strictly better feasible matching of the same agents. Its edge multiset is obtained by replacing one copy of $x$ by an edge whose multiplicity in the optimal triple exceeds its multiplicity in the original matching.
\end{lemma}

\begin{proof}
The partners $x,y$ lie in a feasible triple. Suppose both survive. In the best matching, give the holder of the third edge all of $T$. She gains. To avoid case~(i) of Lemma~\ref{lem:seven}, some deletion from $T$ must leave a pair that some agent prefers to her bundle in the original matching.

The original matching has an acyclic envy graph, since rotating a cycle would improve it. Follow an envy path from a source to the agent who wants the pair. If the source holds a singleton, the original matching gives case~(ii) of Lemma~\ref{lem:seven}. Otherwise shift along the path and give the last agent a copy of the preferred pair. Only the source's edge leaves the list, so we keep at least one of $x,y$. The new pair is allowed even if it overlaps another entry. This improves the matching, a contradiction.

If only $y$ survives, insert $x$ from the given matching into the best triple. The triple is full, so we must swap. The new triple is allowed and strictly worse, so the given matching improves with the same agents matched.
\end{proof}

\section{The structure of live edges}\label{sec:free}

Say that $y$ \emph{beats} $x$ if $y$ survives the comparison in Lemma~\ref{lem:replace}. A live edge is a \emph{loser} if some partner beats it, and \emph{unbeaten} otherwise.

Two consequences will be useful. First, of the three entries in the winning list, one is $y$ and the other two lie on the three goods outside $x,y$. Thus those three goods supply two jointly feasible edges, possibly equal. Second, if the matching we wish to improve already contains $y$, its copy cancels in the exchange. The replacement for $x$ must then come from those three goods.

\paragraph{Where can we put a vacancy?}
If an outside agent is free, give her back her original singleton. Its current holder becomes free. Repeat until all free agents are core agents. This terminates because each restored agent keeps her own singleton, and we never need to remove an edge from the list.

In particular, a feasible two-entry list leaves one agent free, and we may choose a matching in which she is a core agent. Let $h$ be her favorite good in $O$. She can take \emph{any} edge containing $h$ by monotonicity. We call such a good a \emph{center} of the list. Different lists may have different centers.

\paragraph{Adding and replacing entries.}
We can always delete entries from a feasible list. To add one, use \emph{augmentation} from Section~\ref{sec:pairs}. A shorter feasible list can take some excess entry from a longer feasible list, possibly after reassigning bundles.

In particular, if $x,u$ are feasible but $(x,u)$ is not, then neither can repeat and either can replace the other in any two-entry list. Indeed, $(u,u)$ would augment $(x)$ by $u$. And if $(x,d)$ is feasible, augmenting $(u)$ from $(x,d)$ must add $d$, since adding $x$ is impossible. The reverse direction follows by symmetry.

\begin{lemma}\label{lem:free}\leavevmode
\begin{enumerate}[label=(\roman*),leftmargin=2em,topsep=2pt]
\item Every unbeaten edge contains the favorite good in $O$ of each core agent.
\item If $x,y$ are partners, every feasible edge disjoint from $x\cup y$ is live.
\end{enumerate}
\end{lemma}

\begin{proof}
(i) Suppose we can match an unbeaten $y$ leaving free a core agent $c$ whose favorite $h$ lies outside $y$. To add a partner of $y$ while keeping $c$ free, compare this matching with a disjoint triple containing $y$. Two disjoint alternating paths end at the two vacancies. Use the one avoiding $c$. Among all matchings of $y$ and one partner that leave $c$ free, choose the best. Call that partner $x$.

Since $y$ beats $x$, replace $x$ by an edge $d$ disjoint from $x,y$, improving the matching while keeping $c$ free. To contradict our choice of $x$, we need to know that $d$ is itself a partner of $y$.
\begin{itemize}
\item If $h\in d$, give $d$ to $c$ in the old matching. This gives the disjoint triple $x,y,d$.
\item Otherwise, in the new matching give $c$ a pair consisting of $h$ and another good outside $y\cup d$. This completes a disjoint triple containing $y,d$.
\end{itemize}
Either triple certifies the partnership. The improved two-entry matching of $y,d$ still leaves $c$ free, as required for the contradiction.

Match $y$ with two core agents free. Both favor goods in $y$. Either can therefore take $y$ from its holder. Restore any free outside agents to their own singletons. The agent who took $y$ keeps it, so the third core agent is now free and her favorite also belongs to $y$.

(ii) We must show that each feasible edge outside $x\cup y$ occurs in \emph{some} disjoint triple. We are free to change the other two edges. The key is an intersection property that follows from allowing repeated entries.

For a feasible $u$, let $D(u)$ consist of the edges disjoint from $u$ that can be matched with it. Call $u$ \emph{repeatable} if $(u,u)$ is feasible. We claim that
\[
   \text{if $u$ is neither live nor repeatable, then any two edges in $D(u)$ intersect.}
\]
On at least six goods this follows from deletion, augmentation and the existence of centers. Take $d\in D(u)$. A center of $(u,d)$ cannot lie on $u$, since then we could add another copy of $u$. If it lay outside $u\cup d$, we could pair it with another unused good and obtain a disjoint triple. So the center lies on $d$, and we may add a second copy of $d$.

Now take another $e\in D(u)$. Augment $(u,e)$ from $(u,d,d)$. The common copy of $u$ cancels, so the only possible addition is $d$. Hence $(u,e,d)$ is feasible. If $d,e$ were disjoint, this would make $u$ live, proving the claim.

\emph{Back to seven goods.} Fix a feasible disjoint triple $x,y,t$ with spare $g$. Suppose a feasible $u\subseteq t\cup\{g\}$ is not live. A center of $(x,y)$ lies outside $u$, or we could append $u$. Since $x,y$ are disjoint, we may name them so that the center also lies outside $x$. Choose an edge $p$ through the center disjoint from $u,x$. Then $(x,y,p)$ is feasible, even if $p$ overlaps $y$.

If $(x,u)$ were feasible, augmenting it from $(x,y,p)$ would add either $y$ or $p$. Both choices give a disjoint triple containing $u$. Thus $(x,u)$ is infeasible.

\emph{The edges in $D(u)$ form a star.} By the replacement rule above, $u$ cannot repeat and can replace $x$ in any two-entry list. A center $h$ of $(x,t)$ avoids $u$, since otherwise we could append $u$ and delete $t$. Every edge through $h$ can be matched with $x$ and hence with $u$. So $D(u)$ contains all four edges through $h$ on the five goods outside $u$. An edge avoiding $h$ misses at least one of these four. By the intersection property, \emph{every edge in $D(u)$ contains $h$}.

In particular, replacing $x$ in $(x,y)$ gives $y\in D(u)$, so $h\in y$. As $h$ is a center of $(x,t)$, we obtain a feasible disjoint triple $x,t,hg$. The partners $t,hg$ together cover $u$ and $h$. By Lemma~\ref{lem:replace}, the three remaining goods supply two jointly feasible edges. One of them augments $(u)$, giving an edge in $D(u)$ that misses $h$, a contradiction.
\end{proof}

\section{Three selected edges and a common favorite}\label{sec:select}

Take the menu of all losers and call its optimal list $B$. It is nonempty because the initial pairs are partners. Call the entries of $B$ \emph{selected}. An unbeaten edge \emph{marks} each of its partners.

\begin{lemma}\label{lem:select}
The list $B$ consists of three distinct, pairwise intersecting edges with disjoint, nonempty sets of marks. All core agents share a favorite $\omega$.
\end{lemma}

\begin{proof}
\emph{Every selected edge has a mark.} If $x\in B$ loses to $y$, improve the best matching of $B$ by Lemma~\ref{lem:replace}. The incoming edge is $y$ or a live edge outside $x,y$ by Lemma~\ref{lem:free}(ii). It must be unbeaten, or $B$ could improve within the same menu. If it is $y$, it marks $x$. Otherwise it marks both $x,y$, since a free core agent can take it alongside them by Lemma~\ref{lem:free}(i).

\emph{A mark removes exactly one entry.} Let $s$ mark some entry of $B$. Require one copy of $s$ in addition to the loser menu. By Lemma~\ref{lem:free}(i), a free core agent can take $s$ alongside any sublist of at most two entries of $B$. By the menu rule in Section~\ref{sec:pairs}, all the losers chosen now come from $B$, with no increase in multiplicity. Thus the new optimum keeps all entries if $|B|<3$ and all but one otherwise.

On the other hand, \emph{every} entry marked by $s$ must leave. Suppose one remained. Since $s$ beats it and is already present, Lemma~\ref{lem:replace} gives an improving replacement disjoint from $s$. This replacement is live by Lemma~\ref{lem:free}(ii). If it were unbeaten, it would share a core favorite with $s$ by part (i). Hence it is a loser, so the improvement is available in the new menu, contradicting optimality.

We have shown that requiring $s$ removes at most one entry and removes every entry it marks. Thus $B$ is full and each mark belongs to just one selected entry. In particular the entries are distinct, since a mark on a repeated edge would remove both copies.

\emph{The marks force a common favorite.} Pick one mark per entry. All three distinct marks contain every core favorite. Two different favorites would determine a unique pair. Call the common favorite $\omega$.

Each selected edge is disjoint from its mark, so it misses $\omega$. If two were disjoint, a free core agent could take a disjoint pair through $\omega$, making them partners. Comparing them would give a common mark as in the first paragraph, since the winner is itself a loser.
\end{proof}

\paragraph{Colors.}
Give two distinct feasible edges the same color exactly when they cannot be matched together, even allowing overlaps. By augmentation (Section~\ref{sec:free}), such edges can replace each other in every two-entry list, so the rule is transitive. Neither edge can repeat.

Suppose two distinct edges of one color are optional in each of two menus. \emph{One optimum cannot choose the first and the other the second.} To see this, start with a menu offering just these two options. Enlarging it to either menu can only reduce the multiplicity of each old edge. Thus the starting optimum would have to take both, which their common color forbids.

\paragraph{Remove the common favorite.}
Work on $V=O\setminus\{\omega\}$. For each selected edge $e$ keep just its chosen mark $\omega z$ and refer to this mark by its other endpoint $z$. The three marks are distinct, and $z\notin e$.

\emph{The partner test.} Given a feasible edge $p$ in $V$ avoiding $z$, when are $p$ and $\omega z$ partners? The three remaining vertices must contain a feasible edge of a different color from $p$. This also suffices. We can match the two edges together, then give $\omega z$ to a free core agent.

\begin{lemma}[Two partitions]\label{lem:partitions}
At the mark $z$ of a selected edge $e$, the six vertices admit two partitions
\[
zra\mid bst,\qquad zrb\mid ast.
\]
In each partition all feasible edges internal to either triple have one color. The two colors are distinct and both differ from the color of $e$. In each partition the edge opposite $z$ in its triple is feasible, and the other triple contains a feasible unselected edge.
\end{lemma}

\begin{proof}
Require $\omega z$ and offer all its partners. The optimum takes two partners $p_1,p_2$, since a disjoint choice exists. For each $i$, start from this same optimum. Since $\omega z$ beats $p_i$ and is already present, we can replace $p_i$ by an edge $b_i$ disjoint from $p_i,\omega z$ and strictly improve the matching.

If $b_i$ partnered $\omega z$, this improvement would have been available in the original menu. So $b_i$ fails the partner test. The three vertices left over after removing $b_i$ and $z$ contain $p_i$. Thus $b_i$ and $p_i$ have the same color. The two colors differ because $p_1,p_2$ occur together and neither color permits repetition.

\emph{Why is the color of $e$ excluded?} Add just $b_i$ to the partner menu, still requiring $\omega z$. The new optimum must use $b_i$, since the improvement was impossible before. Compare the two choices below. Outside singletons are required in both rows.
\begin{center}
\begin{tabular}{@{}lll@{}}
\sflabel{Optional edges} & \sflabel{Required edge} & \sflabel{Chosen option}\\[2pt]
All losers & None & $e$\\
Partners of $\omega z$, plus $b_i$ & $\omega z$ & $b_i$
\end{tabular}
\end{center}
Both rows offer $e$ and $b_i$. Indeed, $e$ partners $\omega z$, and $b_i$ is a loser by Lemma~\ref{lem:free} since it is live and misses $\omega$. As $b_i$ fails the partner test, $b_i\ne e$. The menu rule gives them different colors. Thus $p_i\ne e$ and $p_i$ is unselected, since $e$ is the only selected partner of $\omega z$.

\emph{Why does each partition have just one color?} Put $P=\{z\}\cup b_i$ and $Q=V\setminus P$. The failed partner test says that every feasible edge in $Q$, including $p_i$, has the color of $b_i$.

If a feasible edge $d$ in $P$ had a different color, we could match $d,p_i$ and give $\omega v$ to a free core agent, where $v$ is the remaining vertex in $P$. The partners $d,\omega v$ would leave exactly $Q$ unused. Lemma~\ref{lem:replace} requires two jointly feasible edges in $Q$. Yet all feasible edges there share the color of $p_i,b_i$, which forbids even repetition.

The two partitions have different colors, so $b_1$ must cross the partition given by $b_2$. Since $b_1$ avoids $z$, it meets $b_2$ in exactly one vertex. Write the two edges as $ra,rb$.
\end{proof}

\section{The forced triangle}\label{sec:triangle}

We now use only the following data. Three distinct, pairwise intersecting feasible edges have distinct marks, one per edge, each off its edge. Each mark gives the two partitions in Lemma~\ref{lem:partitions}. We can forget the matching and the partner test.

\paragraph{Finding three colors.} At a mark $z$, only $ab,zs,zt,rs,rt$ cross both partitions in Lemma~\ref{lem:partitions}. They form a four-cycle and a disjoint edge, so no three pairwise intersect. Thus some selected edge lies within a part and has that partition's color. Now use that edge's own mark. It gives two colors different from the edge's color. At least one is new.

\begin{figure}[!ht]
\centering
\begin{tikzpicture}[
  v/.style={circle,draw=asi2rule,fill=white,line width=0.6pt,minimum size=17pt,inner sep=0pt,font=\small},
  thin/.style={line width=0.9pt},
  bold/.style={line width=2.6pt},
  off/.style={draw=asi2rule,line width=0.6pt,dash pattern=on 2.2pt off 1.8pt}]
\foreach \i/\j/\k/\c [count=\n from 0] in {1/2/3/asi2red,2/1/3/asi2ink,3/1/2/asi2muted}{
  \begin{scope}[xshift=\n*5.2cm]
    \node[v] (a) at (0.8,1.15) {$\i$};
    \node[v] (x) at (0,0) {$x$};
    \node[v] (y) at (1.6,0) {$y$};
    \draw[thin,\c] (a) -- (x);
    \draw[thin,\c] (a) -- (y);
    \draw[off] (x) -- (y);
    \draw[asi2line,line width=0.6pt] (2.1,-0.35) -- (2.1,1.5);
    \node[v] (f) at (3.4,1.15) {$f$};
    \node[v] (j) at (2.6,0) {$\j$};
    \node[v] (k) at (4.2,0) {$\k$};
    \draw[off] (f) -- (j);
    \draw[off] (f) -- (k);
    \draw[bold,\c] (j) -- (k);
  \end{scope}
}
\end{tikzpicture}
\caption{Each partition forces its bold edge and at least one thin solid edge. Dashed edges are infeasible. All feasible internal edges in a partition have its color.}
\label{fig:triangle}
\end{figure}
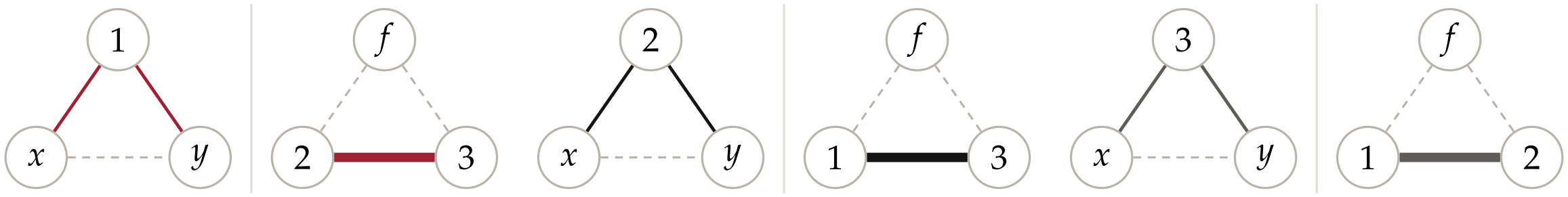

\paragraph{Finding the triangle.} Since $ra,rb$ have the first two colors, a partition of the third color separates $r$ from both $a,b$. If $a,b$ lie with $z$ in this new partition, the pair $st$ stays together in all three partitions. Otherwise $zr$ does. Call the common pair $xy$. Its three companions are distinct. Repeating one would repeat a partition, whose feasible internal edge fixes its color. Label them $1,2,3$, and call the remaining vertex $f$. This gives
\[
xy1\mid f23,\qquad xy2\mid f13,\qquad xy3\mid f12.
\]
Call their colors $1,2,3$, respectively. For $\{i,j,k\}=\{1,2,3\}$, neither $xy$ nor $fi$ is feasible, since each is internal at least twice. Each part needs a feasible edge by Lemma~\ref{lem:partitions}. Hence $1,2,3$ form a triangle. Its edge $jk$ has color $i$, and at least one of $xi,yi$ is feasible. Either has color $i$ if feasible (Figure~\ref{fig:triangle}).

\paragraph{The marks are $x,y,f$.}
In any partition at any mark, the three triangle vertices split two against one, since the triangle has three colors. Let $j,k$ lie together. Their side has color $i$ because it contains $jk$. Its third vertex is one of $x,y,f$. No other edge on this side is feasible. An edge from $f$ to the triangle is infeasible, and a feasible edge from $x$ or $y$ to $j$ or $k$ would have color $j$ or $k$.

Neither $j$ nor $k$ can be the mark, since the edge opposite the mark must be feasible. Thus if a triangle vertex $i$ were a mark, it would have to stand alone among the triangle vertices in both its partitions. Both would then have color $i$, yet each mark gives two colors. The three distinct marks must be $x,y,f$.

\paragraph{Some triangle edge is selected.}
Suppose that no triangle edge is selected. Every feasible edge other than $12,13,23$ joins a vertex of $\{x,y\}$ to a vertex of $\{1,2,3,f\}$. Thus all three selected edges lie in this bipartite graph. Since they intersect pairwise, they must share a vertex, or they would form a triangle. Only $x$ or $y$ can have degree at least three. But each of $x,y$ marks a selected edge missing itself, a contradiction. Relabel so that $23$ is selected.

\paragraph{Both $x$ and $y$ have at least two triangle neighbors.}
One of them, say $x$, does because every triangle vertex has a neighbor in $\{x,y\}$. Thus $x$ cannot lie with two triangle vertices in either of its partitions. It would have a neighbor there, yet only the triangle edge is feasible on that side. If $i$ is the lone triangle vertex with $x$, the feasible edge opposite $x$ must be $yi$ since $fi$ is infeasible. The two colors at $x$ give two different vertices $i$. Hence $y$ has at least two neighbors as well.
\newpage
\paragraph{Both marks would have to go to $23$.}
In every partition at $x$ or $y$, the two triangle vertices on the same side must therefore be on the side away from the mark. By Lemma~\ref{lem:partitions}, its unique feasible edge must be unselected.
\[
\begin{array}{lccc}
\text{Color of partition} & 1 & 2 & 3\\
\text{Only feasible edge away from the mark} & 23 & 13 & 12\\
\text{Partition at }x\text{ or }y & \text{excluded} & \text{required} & \text{required}
\end{array}
\]
Indeed, color $1$ is excluded because $23$ is selected. Both marks need two colors, so each gives colors $2$ and $3$. Neither can mark an edge of these colors. Every selected edge meets $23$ by Lemma~\ref{lem:select}. Figure~\ref{fig:triangle} leaves only one possibility. The feasible edges other than $23$ incident to $2$ are among $12,x2,y2$, of colors $3,2,2$. Similarly every other feasible edge at $3$ has color $2$ or $3$.

Thus $x$ and $y$ would both have to mark $23$, yet we chose them for distinct edges. This proves Lemma~\ref{lem:seven} and hence Theorem~\ref{thm:main}.\qed

\section{Deterministic value queries}\label{sec:queries}

One query returns $v_i(T)$ for one agent and one set. For $m\le n$ we can give each good to a different agent without queries. For unrestricted $m$, two agents with identical submodular valuations can require exponentially many queries \cite{PR20}.

\begin{theorem}\label{thm:queries}
For each $d\in\{1,2,3,4\}$ and $m=n+d$, finding a complete EFX allocation under monotone valuations takes $\Theta(n^2)$ deterministic queries in the worst case, even for weighted coverage. The upper bound is achieved in polynomial time.
\end{theorem}

\begin{proof}
\emph{Upper bound.} Follow Section~\ref{sec:intro}, including the tie-breaking rule. At each stage keep every outside good as a singleton and enumerate all partitions of subsets of $S$ into $|S|-4$ nonempty bundles. Start with the empty partition for $|S|=4$. If a partition uses all of $S$, test it directly. Otherwise require at least two goods per inside bundle and try each outside singleton in turn as the one to receive a spare.

Each test fixes the bundles before assigning their owners. Thus an agent can check all the required comparisons for a proposed bundle without knowing who will get the other bundles. In the bipartite graph between agents and bundles, connect an agent to a bundle if she values it at least as much as each of the following.
\begin{itemize}
\item Every single good in $S$.
\item Every remainder obtained by deleting one good from any of the fixed bundles.
\item The designated outside singleton, if there is one.
\end{itemize}
The first condition enforces the value guarantee, the second enforces EFX and the third ensures that nobody envies the designated singleton. A perfect matching therefore gives precisely the assignment we seek. By Section~\ref{sec:search} some test succeeds. We never need to compute the lexicographic optimum.

There are at most four stages, a constant number of partitions per stage and at most $n$ choices per partition, so $O(n)$ matching tests suffice. We can reuse each value across all these tests.

The initial choices require only singleton values. During a search, every bundle with two or more goods lies inside $S$. Since the sets $S$ are nested, all such queries concern subsets of the last $S$. The final addition may form a pair containing a good outside this set, but the two deletion tests use only singleton values. We never need to query that pair. Ignoring dummies, the total cost is at most $n(m+2^7)$ queries.

\newpage
\emph{Lower bound.} Let $n\ge d$, $k=n-d$ and $t=\lfloor k/2\rfloor$. Each agent values each singleton independently at $m-1$ or $m$. The empty set has value zero and every bundle of size at least two has value $m$. This is weighted coverage. For each agent use $m$ unit features. A low good $g$ covers all features except $g$, and a high good covers all. Any two goods cover every feature.

For each good separately, answer $m-1$ for the first $t$ distinct agents queried on its singleton, then $m$ for the others. Repeat answers consistently. Every completion of the unqueried entries gives a deterministic algorithm the same transcript and output.

Since $m>n$, some bundle has at least two goods. Removing one leaves positive value, so no agent can be empty-handed. Only $d$ goods remain after counting one per agent. Thus at least $k$ agents hold singletons. Fix a good $g$ in a nonsingleton bundle. Each singleton owner $i$ with good $h_i$ needs $v_i(h_i)\ge v_i(g)$ by deleting a different good from that bundle and applying monotonicity.

The algorithm must have seen a low value on $g$ for $i$ or a high value on $h_i$ for $i$. Otherwise set $v_i(h_i)=m-1$ and $v_i(g)=m$ without changing the transcript. This violates EFX. At most $t$ owners saw a low answer on $g$, so at least $k-t$ need a high answer on their own distinct goods. Each costs at least $t+1$ queries, giving $(k-t)(t+1)=\lfloor (k+1)^2/4\rfloor$.
\end{proof}

\section*{AI Disclosure}

We used the ASI\textsuperscript{2} agent system with GPT 6.2 Astra and Gemini 4 Neon.

\hypersetup{urlcolor=asi2ink}
\bibliographystyle{alpha}
\bibliography{refs}

@misc{AMM26,
  author       = {Hannaneh Akrami and Simon Mackenzie and Alexander Mayorov and Kurt Mehlhorn and Shreyas Srinivas and Mashbat Suzuki and Christoph Weidenbach},
  title        = {{\href{https://arxiv.org/abs/2604.18216v4}{{EFX} need not exist}}},
  howpublished = {arXiv:2604.18216v4},
  year         = {2026}
}

@misc{Bra26,
  author       = {J. Bratby},
  title        = {{\href{https://doi.org/10.5281/zenodo.22665180}{Complete {EFX} allocations with four more goods than agents}}},
  howpublished = {Zenodo},
  note         = {{\href{https://github.com/jb11206/EFX_four-more-goods-than-agents/blob/b1fc0737e66fdfd7d786b3e364358065dec322f4/THEOREM.md}{Theorem and proof materials}}},
  year         = {2026}
}

@article{CKM19,
  author  = {Ioannis Caragiannis and David Kurokawa and Herv{\'e} Moulin and Ariel D. Procaccia and Nisarg Shah and Junxing Wang},
  title   = {{\href{https://doi.org/10.1145/3355902}{The unreasonable fairness of maximum {Nash} welfare}}},
  journal = {ACM Transactions on Economics and Computation},
  volume  = {7},
  number  = {3},
  note    = {Article 12},
  year    = {2019}
}

@article{CKMS21,
  author  = {Bhaskar Ray Chaudhury and Telikepalli Kavitha and Kurt Mehlhorn and Alkmini Sgouritsa},
  title   = {{\href{https://doi.org/10.1137/20M1359134}{A little charity guarantees almost envy-freeness}}},
  journal = {SIAM Journal on Computing},
  volume  = {50},
  number  = {4},
  pages   = {1336--1358},
  year    = {2021}
}

@article{FO22,
  author  = {Alex Fink and Jorge Alberto Olarte},
  title   = {{\href{https://doi.org/10.1112/jlms.12505}{Presentations of transversal valuated matroids}}},
  journal = {Journal of the London Mathematical Society},
  volume  = {105},
  pages   = {24--62},
  year    = {2022}
}

@inproceedings{LMMS04,
  author    = {Richard J. Lipton and Evangelos Markakis and Elchanan Mossel and Amin Saberi},
  title     = {{\href{https://doi.org/10.1145/988772.988792}{On approximately fair allocations of indivisible goods}}},
  booktitle = {Proceedings of the 5th ACM Conference on Electronic Commerce},
  pages     = {125--131},
  year      = {2004}
}

@article{Mah24,
  author  = {Ryoga Mahara},
  title   = {{\href{https://doi.org/10.1287/moor.2022.0044}{Extension of additive valuations to general valuations on the existence of {EFX}}}},
  journal = {Mathematics of Operations Research},
  volume  = {49},
  number  = {2},
  pages   = {1263--1277},
  note    = {{\href{https://arxiv.org/abs/2107.09901}{Preprint}}},
  year    = {2024}
}

@article{PR20,
  author  = {Benjamin Plaut and Tim Roughgarden},
  title   = {{\href{https://doi.org/10.1137/19M124397X}{Almost envy-freeness with general valuations}}},
  journal = {SIAM Journal on Discrete Mathematics},
  volume  = {34},
  number  = {2},
  pages   = {1039--1068},
  year    = {2020}
}

\end{document}